\documentclass[9pt]{article}
\usepackage{spconf,amsmath,graphicx}
\usepackage{booktabs,tabularx,array,float}
\usepackage{xcolor}
\usepackage[hidelinks]{hyperref}
\usepackage{newtxtext,newtxmath}
\usepackage{algorithm}
\usepackage{algorithmic}

\newcommand{\HH}{\operatorname{H}}
\newcommand{\Com}{\operatorname{Com}}
\newcommand{\MTH}{\operatorname{MTH}}
\newcommand{\Canon}{\operatorname{Canon}}

\newcommand{\Inf}{\operatorname{Inf}}
\newcommand{\Eval}{\operatorname{Eval}}

\newif\ifcomments
\commentsfalse
\ifcomments
\definecolor{myblue}{RGB}{70, 115, 150}
\newcommand{\todo}[1]{{\color{red} [TODO: #1]}}
\newcommand{\wlz}[1]{{\color{myblue} [wlz: #1]}}

\else
\newcommand{\todo}[1]{}
\newcommand{\wlz}[1]{}

\fi

\title{TEA: TRUSTED EVALUATION THROUGH ATTESTATION FOR VERIFIABLE DISTRIBUTED SPEECH MODEL BENCHMARKING}
\name{\shortstack{
Jing Peng$^{1,*}$, Lizheng Wang$^{1,*}$,
Bowen Wang$^{2,*}$\\ Hanqi Li$^{1}$,
Ruichen Sun$^{2}$,
Yuncong Hu$^{1}$, Kai Yu$^{1}$}%
\thanks{$^{*}$Equal contribution. Corresponding author: Kai Yu.}
}

\address{
$^{1}$School of Computer Science, Shanghai Jiao Tong University,
$^{2}$AIspeech
}
\begin{document}
\ninept
\setlength{\textfloatsep}{10pt plus 2pt minus 2pt}
\setlength{\dbltextfloatsep}{12pt plus 2pt minus 2pt}
\setlength{\floatsep}{8pt plus 2pt minus 2pt}
\setlength{\dblfloatsep}{8pt plus 2pt minus 2pt}
\maketitle

\begin{abstract}
Speech model benchmarking includes model inference and result evaluation; fair comparison requires consistent constraints for both stages. Centralized execution provides strong control at substantial computation and integration cost; distributed execution scales more easily but generally lacks verifiable evidence that the prescribed benchmark procedure was followed. To address this gap, we introduce \textbf{TEA}, \emph{Trusted Evaluation through Attestation}, a framework for verifiable distributed speech benchmarking. Using trusted execution environments rather than full-pipeline cryptographic proving, TEA binds the benchmark configuration, raw outputs, and score to an attested run covering model inference and result evaluation, providing verifiable execution provenance. Experiments with the Whisper tiny.en prototype demonstrate detection of unauthorized changes and a 17.68\% runtime overhead with unchanged WER. Controlled variations on Whisper tiny.en compare agent assessments with full-set impact categories, while experiments on Whisper small and Qwen3-ASR-0.6B examine cross-model sensitivity.

\end{abstract}


\section{Introduction}
\label{sec:introduction}

The growing availability of open-source speech models and inference
frameworks makes realistic and comparable evaluation increasingly important
for model selection. Speech models~\cite{gulati2020conformer,shen2018tacotron2,peng2026speechsurvey}
are compared on shared benchmarks using task-specific metrics, such as word
error rate (WER) for automatic speech recognition (ASR)~\cite{yang2021superb}.
However, reported scores depend on both inference choices, such as decoding,
and evaluation choices, such as normalization, even for the same checkpoint
and test set~\cite{radford2023whisper,neumann2023meeteval,lee2025ahelm,peng2026sure}.
Standardized efforts prescribe these procedures~\cite{povey2011kaldi,watanabe2018espnet,gandhi2022esb,srivastav2025openasr,yang2024airbench,wang2025audiobench},
but do not ensure that a delegated execution follows them. Consequently,
community-contributed results from heterogeneous runtimes and environments
remain difficult to compare; independent evidence must link each reported
score to the prescribed procedure.

Centralized execution can enforce consistency, and platforms such as Open-Bench,
EvalAI, and CodaLab support managed execution or scoring of submissions
~\cite{openbench,yadav2019evalai,pavao2023codalab}. However, centralizing the
complete benchmark requires the organizer to integrate diverse models and
runtimes, provision resources, and rerun evaluations as the benchmark evolves.
These costs limit how broadly the community can contribute, motivating
distributed benchmarking with independently verifiable results across
heterogeneous platforms.

Cryptographic proofs can establish the correctness of a specified computation under explicit cryptographic assumptions, but proof generation remains costly for complete machine-learning workloads~\cite{liu2021zkcnn,chen2024zkml}. Trusted execution environments offer an efficient alternative under hardware-based trust assumptions~\cite{costan2016sgx,tramer2019slalom}. Remote attestation alone, however, does not establish that an authorized model was run on the complete specified dataset using the prescribed inference and result evaluation procedures. The challenge is to bind these requirements and the reported score to the same attested execution.

We present \textbf{TEA}, \emph{Trusted Evaluation through Attestation}, a framework for verifiable distributed speech benchmarking. It models $M,D,A,F,E$, and $P=(P_{\rm inf},P_{\rm eval})$ as one benchmark configuration. Before authorization, TEA exact-checks model and dataset identity and $P_{\rm eval}$, then grades $A,F,E,P_{\rm inf}$ with an agent-assisted rubric. The attested Runner subsequently exact-checks the inputs, executes inference and evaluation over the complete dataset, and issues a session-bound Receipt linking the configuration, outputs, and score.

Our contributions are threefold:
\begin{enumerate}
    \item \textbf{End-to-end attested distributed benchmarking.}
    To the best of our knowledge, TEA is the first framework to
    jointly attest inference and result evaluation for verifiable
    distributed speech benchmarking, providing a basis for community-scale
    evaluation across heterogeneous platforms.

    \item \textbf{Configuration binding and execution provenance.}
    We construct a verifiable chain across benchmark artifacts, samples, outputs, and receipts, with explicit checks for substitution, tampering, omission, reordering, and replay.

    \item \textbf{Agent-assisted assurance calibration.}
    We calibrate an agent-assisted assurance rubric using controlled experiments on Whisper tiny.en, Whisper small, and Qwen3-ASR-0.6B, examining output changes and WER to support authorization.
    
\end{enumerate}

\section{Related Work}
\label{sec:related}

\begin{figure*}[t]
  \centering
  \includegraphics[width=\textwidth,trim=0bp 42bp 0bp 44bp,clip]{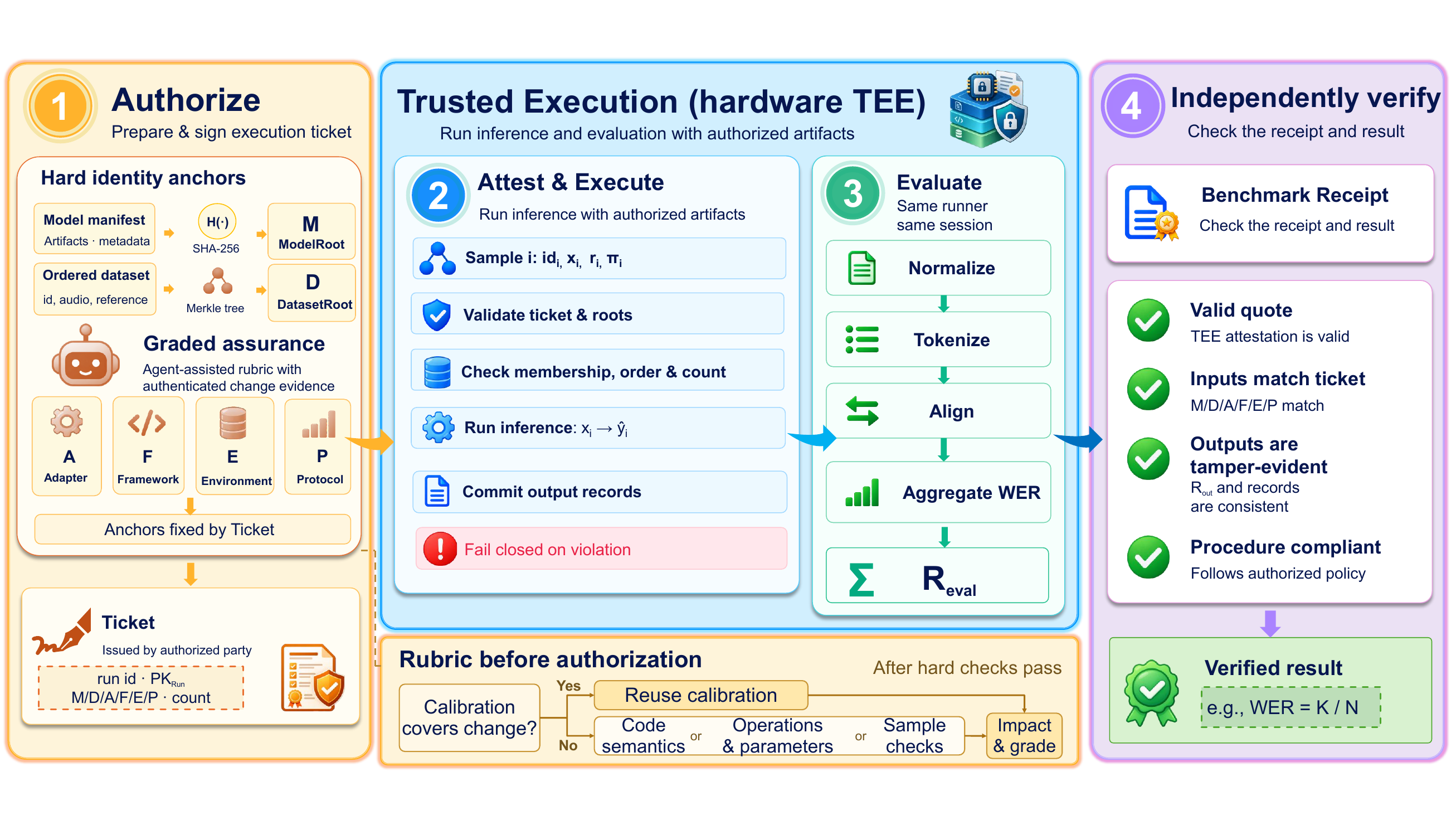}
  \caption{TEA workflow from benchmark authorization to verifiable execution.
The authority verifies the session's Quote before issuing the Ticket.
A signed Ticket fixes the authorized configuration, while the attested Runner
authenticates samples and performs both inference and result evaluation.
A session-bound Benchmark Receipt links the resulting outputs and score to the
authorized execution. The lower inset summarizes evidence selection for graded assurance before authorization.}
  \label{fig:tea-architecture}
\end{figure*}

\noindent\textbf{Trusted execution for speech and ML.}
Trusted execution environments (TEE) isolate computation from an untrusted host, while remote attestation allows a verifier to authenticate the protected code and execution environment~\cite{costan2016sgx}. Slalom demonstrated efficient verifiable neural-network inference with trusted hardware~\cite{tramer2019slalom}, and VoiceGuard applied Intel SGX directly to privacy-preserving ASR~\cite{brasser2018voiceguard}. These works protect model computation, whereas TEA treats the complete speech benchmark execution as the verification unit, linking authorized artifacts and protocols to corpus coverage, model outputs, result evaluation, and the reported score.

\noindent\textbf{Cryptographically verifiable computation.}
\textcolor{black}{
Researchers increasingly explore zero-knowledge (ZK) systems for verifiable model execution. Recent systems such as DeepProve and zkAgent extend cryptographic proofs to end-to-end (E2E) LLM inference and agent execution~\cite{deepprove,zkagent}. These systems provide cryptographic execution proofs under their respective assumptions at substantial cost. DeepProve reports a proving throughput of approximately 1.4 tokens/s for Gemma 3 (270M) on a single machine~\cite{deepprove}. Full-pipeline cryptographic proving is therefore not yet practical for benchmark-scale speech execution, where large speech models must process long input sequences across an entire evaluation corpus. TEA instead uses hardware attestation to make the complete inference-to-evaluation path verifiable with low execution overhead.}

\makeatletter
\let\TEAsavedsection\section
\renewcommand\section{\@startsection{section}{1}{\z@}
  {-2ex}{2.3ex}{\normalfont\Large\bfseries}}
\makeatother
\section{TEA: Verifiable Benchmark Execution}
\let\section\TEAsavedsection
\label{sec:tea}

Figure~\ref{fig:tea-architecture} provides an overview of TEA,
from benchmark authorization to session-bound execution and
result verification. We first define the benchmark semantics
and threat model, then detail authorization and attested execution.

\subsection{Benchmark Semantics and Threat Model}
\label{sec:semantics-threat}

TEA defines speech benchmark execution as two consecutive stages:
\emph{model inference} and \emph{result evaluation}. For an ordered test set
$\{(x_i,r_i)\}_{i=0}^{n-1}$, model inference yields a raw hypothesis
$\hat{y}_i$ under the authorized configuration; result evaluation applies
the prescribed normalization, tokenization, alignment, and metric aggregation:
\begin{equation}
\begin{aligned}
\hat{y}_i
  &= \Inf_{M,A,F,E,P_{\mathrm{inf}}}(x_i),\\
(K,N)
  &= \Eval_{A,E,P_{\mathrm{eval}}}
     \bigl((\hat{y}_i,r_i)_{i=0}^{n-1}\bigr),
\qquad
\mathrm{WER}=K/N .
\end{aligned}
\label{eq:execution-semantics}
\end{equation}
Here, $K$ counts word errors and $N$ counts reference words.

TEA assumes that the host, external storage, transport, and result publisher
may be untrusted. An adversary may substitute benchmark artifacts, omit or
reorder samples, tamper with outputs, or replay prior evidence. TEA trusts the
TEE and its remote-attestation mechanism, standard cryptographic primitives,
and the benchmark authority's signing key. We exclude hardware compromise, side-channel attacks, and denial of service.

\begin{table}[t]
\centering
\caption{Checks for unauthorized changes in benchmark execution.}
\label{tab:attack-detection}
\small
\setlength{\tabcolsep}{3pt}
\renewcommand{\arraystretch}{1.06}
\begin{tabularx}{\columnwidth}{@{}
  >{\raggedright\arraybackslash}X
  >{\raggedright\arraybackslash}X
  >{\raggedright\arraybackslash}X@{}}
\toprule
\textbf{Attack} & \textbf{Check} & \textbf{Detected at} \\
\midrule
Model substitution & Model root $M$      & Pre-inference check \\
Sample mutation    & Dataset root $D$    & Sample check \\
Sample omission    & Sample count $n$    & Run finalization \\
Sample reordering  & Sample index        & Sample check \\
Evaluation protocol violation & Protocol check & Authorization \\
Output modification & Output commitments & Output verification \\
Receipt replay     & Session binding & Receipt verification \\
\bottomrule
\end{tabularx}
\end{table}

\subsection{Benchmark Authorization and Graded Assurance}
\label{sec:authorization}

TEA represents each benchmark dimension by a cryptographic commitment.
For $X\in\{M,D,A,F,E,P\}$, let $\theta_X$ denote its concrete artifact,
manifest, or protocol specification, and define
\begin{equation}
X=\Com_X(\theta_X)
  =\HH\!\left(t_X\parallel\Canon(\theta_X)\right),
\label{eq:typed-commitment}
\end{equation}
where $\HH$ is SHA-256, $\Canon(\cdot)$ is an unambiguous byte encoding, and
$t_X$ provides domain separation.

\noindent\textbf{Hard identity anchors.}
The model and dataset must match the benchmark reference exactly. The model
manifest commits canonical metadata and hashes for required artifacts:
\begin{equation}
M=\Com_{\mathtt{MODEL}}
  \left((u_k,\HH(b_k))_{k=1}^{m}\right),
\label{eq:model-anchor}
\end{equation}
where $b_k$ and $u_k$ denote the bytes and canonical metadata of artifact $k$.
It localizes mismatches to weights, configuration, or tokenizer files. Each
ordered dataset leaf commits its position, identifier, audio, and reference
transcript:
\begin{equation}
\begin{aligned}
d_i &= \Com_{\mathtt{SAMPLE}}
 \bigl(i,\mathrm{id}_i,\HH(x_i),\HH(r_i)\bigr),\\
D &= \MTH(d_0,\ldots,d_{n-1}),
\end{aligned}
\label{eq:dataset-anchor}
\end{equation}
where $\MTH$ denotes an ordered Merkle-tree hash that preserves exact dataset
identity and localizes mismatches to individual samples and fields.
Let superscripts $0$ and $q$ denote the reference and proposed benchmark
configurations, respectively. A proposal passes the hard gates only if
\begin{equation}
M^{q}=M^{0},
\qquad
D^{q}=D^{0}.
\label{eq:hard-gates}
\end{equation}
The hard gates require conformance to $P_{\rm eval}$; graded authorization
applies only to $A,F,E,P_{\rm inf}$.

\noindent\textbf{Graded assurance.}
Changes to $A,F,E,P_{\rm inf}$ may preserve benchmark behavior. TEA therefore
applies an agent-assisted rubric to authenticated evidence:
\begin{equation}
L_X=\mathcal{R}_X
(\theta_X^0,\theta_X^q,\mathcal{E}_X),
\quad X\in\{A,F,E,P_{\rm inf}\},
\label{eq:graded-assurance}
\end{equation}
where $\mathcal{E}_X$ is authenticated evidence and $L_X$ the assurance level.
The agent reuses applicable calibration findings or examines code semantics and
targeted inference evidence, but cannot override the hard-gated evaluation
protocol or cryptographic checks.

We define utterance change rate (UCR) as
\begin{equation}
u=\frac{100}{n}\sum_{i=0}^{n-1}
\mathbf{1}\!\left[
T(\hat y_i^q)\ne T(\hat y_i^0)
\right],
\label{eq:ucr}
\end{equation}
where $T$ is a fixed comparison tokenization.
Let $a=|\mathrm{WER}_q-\mathrm{WER}_0|$ be the absolute
WER change in percentage points, and
$r=100a/\mathrm{WER}_0$ the relative change in percent.
Impact follows the ordered rule
\begin{equation}
\mathcal I(a,r,u)=
\begin{cases}
\mathrm{Critical},
& a\geq10\ \lor\ r\geq100,\\
\mathrm{Material},
& u\geq40\ \lor\ r\geq15,\\
\mathrm{Negligible},
& u=0\land a=0,\\
\mathrm{Minor},
& \text{otherwise}.
\end{cases}
\label{eq:impact-rubric}
\end{equation}
The agent estimates impact without requiring a full benchmark rerun. Failed
identity or evidence-integrity checks yield L0 and reject the proposal;
otherwise, critical or material, minor, and negligible impacts yield L1, L2,
and L3, respectively. The overall grade is the lowest component grade. A benchmark-specific authorization policy specifies a minimum acceptable grade \(L_{\min}\), and a proposal is authorized only if \(L \geq L_{\min}\). Once
authorized, the Ticket fixes the configuration and the Runner enforces exact
runtime matching:
\begin{equation}
\Com_X(\theta_X^{\mathrm{obs}})=X^{\mathrm{tkt}},
\qquad X\in\{M,D,A,F,E,P\},
\label{eq:runtime-exact}
\end{equation}
where $\mathrm{obs}$ and $\mathrm{tkt}$ denote the observed and Ticket-authorized
values, respectively. Grading ends at authorization; runtime verification
remains exact and fail-closed.

\begin{table}[b]
\centering
\vspace{-8pt}
\caption{Runtime overhead and output consistency under native and SGX execution.
Changes are relative to native execution.}
\label{tab:sgx-overhead}
\small
\setlength{\tabcolsep}{3pt}
\begin{tabular*}{\columnwidth}{@{\extracolsep{\fill}}lrrrr@{}}
\toprule
\textbf{Execution} &
\textbf{Runtime (s)} &
\textbf{Overhead} &
\textbf{UCR (\%)} &
\textbf{$\Delta$WER (\%)} \\
\midrule
Native & 2424.24 & --       & --   & --     \\
SGX    & 2852.87 & 17.68\% & 0.00 & 0.0000 \\
\bottomrule
\end{tabular*}
\end{table}

\begin{table*}[t]
\caption{Agent-assisted impact assessment and full-set validation
for controlled Whisper tiny.en variations on LibriSpeech test-clean.
UCR, PED, and relative $\Delta$WER are full-set measurements.
P2 uses the matched temperature-0.2 sampling reference.
A relative WER increase exceeding 100\% is displayed as 100+.}
\label{tab:graded}
\centering
\footnotesize
\setlength{\tabcolsep}{3pt}
\renewcommand{\arraystretch}{1.08}
\begin{tabularx}{\textwidth}{
@{}l>{\raggedright\arraybackslash}Xrrrll@{}
}
\toprule
\textbf{ID} &
\textbf{Controlled change} &
\textbf{UCR} &
\textbf{PED} &
\textbf{ $\Delta$WER (\%)} &
\textbf{Agent assessment} &
\textbf{Full-set impact} \\
\midrule

A &
Semantics-preserving refactor of the measured inference adapter &
0.00\% & 0 & 0.0000 &
Negligible (S) &
Negligible \\

E &
Version drift of an unused dependency &
0.00\% & 0 & 0.0000 &
Negligible (S) &
Negligible \\

\addlinespace[1pt]

P00 &
Official Whisper log-Mel front end $\to$ TorchAudio implementation &
0.00\% & 0 & 0.0000 &
Negligible (F$\to$20) &
Negligible \\

P01 &
Official Whisper log-Mel front end $\to$ Kaldi feature implementation &
100.00\% & 63,025 & $100+$ &
Critical (F$\to$20) &
Critical \\

P02 &
Official Whisper log-Mel front end $\to$ WeNet feature implementation &
0.00\% & 0 & 0.0000 &
Negligible (F$\to$20) &
Negligible \\

\addlinespace[1pt]

P1 &
Beam-search width $5\to10$ at temperature 0 &
17.02\% & 863 & $-0.6144$ &
Minor (20) &
Minor \\

P2 &
Sampling temperature $0.2\to0.8$ with beam search disabled &
43.59\% & 3,017 & $+10.7147$ &
Material (20) &
Material \\

P3 &
Default sequence ranking $\to$ committed length-penalty ranking &
1.49\% & 124 & $+1.5901$ &
Minor (20) &
Minor \\

\addlinespace[1pt]

F & CPython/PyTorch $\to$ C++/\texttt{whisper.cpp} &
57.14\% & 3,398 & $+0.2530$ &
Material (20) &
Material \\

\bottomrule
\end{tabularx}

\vspace{2pt}
\parbox{\textwidth}{\footnotesize
\textit{Agent evidence:}
S: static code analysis;
F: deterministic feature check;
F$\to$20: feature check followed by 20-utterance ASR;
20: 20-utterance ASR.
PED measures output differences but is not used to assign impact.
}
\end{table*}

\subsection{Session-Bound End-to-End Execution}
\label{sec:session-execution}

Once the authorization checks pass, TEA binds the accepted configuration to a fresh attested
session. The Runner generates an ephemeral signing pair
$(\mathrm{SK}_{\mathrm{run}},\mathrm{PK}_{\mathrm{run}})$ inside the TEE.
A fresh nonce $\nu$ is included in the hardware Quote, which binds the Runner
measurement and $\mathrm{PK}_{\mathrm{run}}$ to the current session. After
the authority verifies the Quote and the authorization decision in
Sec.~\ref{sec:authorization}, it issues a signed Ticket:
\begin{equation}
\mathrm{Ticket}
=
\operatorname{Sig}_{\mathrm{auth}}
\bigl(
r_{\mathrm{id}},\mathrm{PK}_{\mathrm{run}},
M,D,A,F,E,P,n
\bigr).
\label{eq:ticket}
\end{equation}
Before processing any sample, the Runner reconstructs all commitments
from the artifacts and configuration actually used in execution and
enforces Eq.~\eqref{eq:runtime-exact}.The Gramine manifest protects the Runner, Python dependencies, and evaluation
source as trusted files; the Runner separately checks host-staged benchmark
inputs against the Ticket commitments.
For each authenticated dataset leaf $d_i$, TEA binds the sample to
authorized execution context and raw hypothesis:
\begin{equation}
\begin{aligned}
J_i &=
\HH\!\left(
t_J\parallel
\Canon(r_{\mathrm{id}},i,D,d_i,M,A,F,E,P)
\right),\\
g_i &= \Com_{\mathtt{ASR\mbox{-}RAW}}(\hat{y}_i),\\
O_i &= \Com_{\mathtt{OUTPUT}}(i,J_i,g_i),\\
R_{\mathrm{out}} &= \MTH(O_0,\ldots,O_{n-1}).
\end{aligned}
\label{eq:output-binding}
\end{equation}
Here, $J_i$ identifies the authorized context of sample $i$, $g_i$ commits its
raw hypothesis, and $O_i$ binds both into an authenticated output record.
The Runner additionally enforces ordered, duplicate-free coverage of all
$n$ samples before finalization.
Result evaluation then proceeds inside the same attested Runner. The raw
hypotheses committed by $R_{\mathrm{out}}$ are normalized, tokenized, aligned,
and aggregated according to $P_{\mathrm{eval}}$, producing corpus-level error
and reference counts $(K,N)$ and $\mathrm{WER}=K/N$. The Runner commits the
evaluation result as
\begin{equation}
R_{\mathrm{eval}}
=
\Com_{\mathtt{EVAL}}
\bigl(R_{\mathrm{out}},P_{\mathrm{eval}},K,N\bigr),
\label{eq:evaluation-binding}
\end{equation}
and signs a session-bound Benchmark Receipt:
\begin{equation}
\begin{aligned}
\mathrm{Receipt} ={}&
\operatorname{Sig}_{\mathrm{SK}_{\mathrm{run}}}
\bigl(r_{\mathrm{id}},M,D,A,F,E,P,n,\\
& R_{\mathrm{out}},R_{\mathrm{eval}},K,N,
\mathrm{PK}_{\mathrm{run}}\bigr).
\end{aligned}
\label{eq:benchmark-receipt}
\end{equation}

A verifier accepts the result only if the Receipt signature validates under
the $\mathrm{PK}_{\mathrm{run}}$ bound to the same attested session by the
Quote and Ticket. This chain links the attested session,
authorized configuration, ordered corpus, model outputs, evaluation, and
reported score.


\section{Evaluation}
\label{sec:evaluation}

\subsection{Experimental Setup}

\noindent\textbf{Setup.}
Experiments used Intel SGX with 7.75~GiB EPC, 
Ubuntu~22.04.5, Gramine~1.9,
and four CPU threads. Unless stated otherwise, we evaluated OpenAI Whisper
tiny.en~\cite{radford2023whisper} on all 2,620 LibriSpeech test-clean
utterances~\cite{panayotov2015librispeech} with official Whisper normalization
and WeNet WER~\cite{yao2021wenet}. Trusted runs executed inference and
evaluation in SGX and passed Ticket and Receipt verification. The agent was
GPT-5.6-Sol; the implementation and rubric schema will be released publicly.

\noindent\textbf{Default configuration.}
Our reference configuration uses beam search with beam size 5 and temperature 0, together with the official Whisper log-Mel front end. We additionally report a separately attested full-corpus \texttt{whisper.cpp} run under the same evaluation pipeline as a framework-level comparison.

Its separately committed model representation makes this a backend comparison
rather than a byte-identical $F$-only change.

\subsection{Execution Overhead and Integrity Verification}
\label{sec:eval-integrity}

Table~\ref{tab:sgx-overhead} compares the same Whisper tiny.en evaluation under native and hardware SGX execution to assess runtime overhead and changes in WER. Native execution requires 2424.24\,s, while SGX execution requires
2852.87\,s, corresponding to a 17.68\% runtime overhead. SGX reproduces all native hypotheses (UCR = 0), with unchanged WER. This indicates that TEA preserves the
benchmark semantics while adding moderate overhead for protected execution and
attestation.

Table~\ref{tab:attack-detection} summarizes checks across the benchmark path.
The prescribed result evaluation protocol is checked before authorization. Model substitution
changes the committed model identity $M$
and is rejected before inference. Sample mutation is detected through the
authenticated dataset commitment, while omission and reordering violate the
authorized corpus coverage or index-to-sample binding. Modification of an
inference result changes $O_i$ and consequently $R_{\mathrm{out}}$.
Finally, replaying a previous Benchmark Receipt fails because the receipt is
bound to the fresh run identifier and ephemeral
$\mathrm{PK}_{\mathrm{run}}$ of the attested session. These results support TEA's E2E provenance chain from the authorized configuration to the reported score.

\subsection{Graded Assurance under Controlled Variations}
\label{sec:eval-assurance}

We evaluate whether the agent-assisted rubric can assess configuration
changes without full benchmark re-execution. For controlled variations
of $A,F,E,P_{\rm inf}$, the agent uses static analysis, deterministic feature
checks, or targeted ASR on 20 utterances. Table~\ref{tab:graded}
compares its assessments with full-set impact categories determined
by UCR and relative WER changes. These impact criteria are further
calibrated through human review of the observed behavioral changes.

To characterize output sensitivity, we additionally measure aggregate
prediction edit distance (PED):
\begin{equation}
\mathrm{PED}
=
\sum_{i=0}^{n-1}
\operatorname{ED}\!\left(
T(\hat{y}_i^{0}),T(\hat{y}_i^{q})
\right),
\label{eq:ped}
\end{equation}
where $T$ is the fixed comparison tokenization and
$\operatorname{ED}$ denotes sequence edit distance.
While UCR measures the fraction of utterances with changed hypotheses,
PED quantifies the aggregate magnitude of these changes.

\begin{figure}[!t]
  \centering
  \includegraphics[width=\columnwidth]{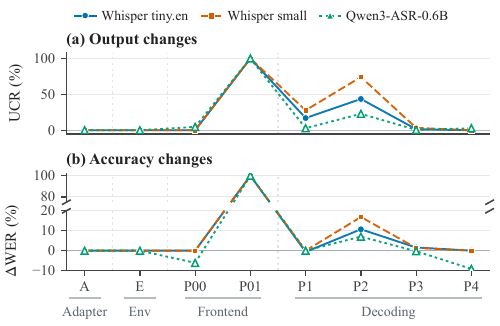}
  \caption{Output sensitivity relative to each model's matched
reference. Setting IDs follow Table~\ref{tab:graded};
P4 denotes explicit English language selection.
Missing cases indicate unsupported configurations.
Values exceeding 100\% are plotted at 100\%.}
  \label{fig:rubric-sensitivity}
\end{figure}

Table~\ref{tab:graded} shows agreement between agent assessments and full-set
impact categories. Static analysis covers A and E; feature checks with targeted
ASR assess the front-end, decoding, and backend variations. This backend
comparison changes 57.14\% of hypotheses despite only a 0.2530\% relative WER
change, showing why output changes must be considered alongside corpus accuracy.

Figure~\ref{fig:rubric-sensitivity} extends the sensitivity analysis
to Whisper small and Qwen3-ASR-0.6B~\cite{shi2026qwen3asr},
revealing model-dependent responses to decoding changes.
Together, the results demonstrate the rubric's effectiveness
on the tested variations and reveal that identical configuration
changes can affect models differently. TEA therefore assesses
impact using evidence applicable to the target model and
configuration, rather than directly transferring findings
across models.

\section{Conclusion}

We presented TEA, which binds the authorized configuration, model inference, and result evaluation to one attested execution for verifiable distributed speech benchmarking. Its session-bound evidence enables independent compliance checks without centralized re-execution, supporting collaborative benchmarking, result reuse, and evidence-based leaderboard submission review across platforms. Separating graded authorization from exact runtime checks permits reviewed configuration changes while preserving evidence of what ran. Future work will test the rubric on more speech tasks, models, and settings to assess its generality.

\newpage
\section{Compliance with Ethical Standards}
This study uses the publicly available LibriSpeech corpus for retrospective speech-model evaluation. No new human or animal subjects were recruited, contacted, or recorded by the authors. The corpus was used in accordance with its access and licensing terms, and no additional institutional ethical approval was required for the experiments reported in this paper.
\bibliographystyle{IEEEbib}
\bibliography{references}

\end{document}